\documentclass[lettersize,journal]{IEEEtran}
\usepackage{amsmath,amsfonts}
\usepackage{algorithmic}
\usepackage{algorithm}
\usepackage{array}
\usepackage[caption=false,font=normalsize,labelfont=sf,textfont=sf]{subfig}
\usepackage{textcomp}
\usepackage{stfloats}
\usepackage{url}
\usepackage{verbatim}
\usepackage{graphicx}
\usepackage{cite}

\newtheorem{proposition}{Proposition}
\usepackage{bm}

\def\begquo{\begin{quote}}
\def\endquo{\end{quote}}
\def\begequarr{\begin{eqnarray}}
\def\endequarr{\end{eqnarray}}
\def\begequarrs{\begin{eqnarray*}}
\def\endequarrs{\end{eqnarray*}}
\def\begarr{\begin{array}}
\def\endarr{\end{array}}
\def\begequ{\begin{equation}}
\def\endequ{\end{equation}}

\def\begdes{\begin{description}}
\def\enddes{\end{description}}
\def\begenu{\begin{enumerate}}
\def\begite{\begin{itemize}}
\def\endite{\end{itemize}}
\def\endenu{\end{enumerate}}

\def\lef[{\left[\begin{array}}
\def\rig]{\end{array}\right]}

\def\begcen{\begin{center}}
\def\endcen{\end{center}}
\def\begrem{\begin{remark}\rm}
\def\endrem{\end{remark}}
\def\begdef{\begin{definition}}
\def\enddef{\end{definition}}
\def\begpro{\begin{proposition}}
\def\endpro{\end{proposition}}
\def\begfac{\begin{fact}}
\def\endfac{\end{fact}}
\def\begass{\begin{assumption}}
\def\endass{\end{assumption}}
\def\begsubequ{\begin{subequations}}
\def\endsubequ{\end{subequations}}

\def\begquo{\begin{quote}}
\def\endquo{\end{quote}}
\def\begequarr{\begin{eqnarray}}
\def\endequarr{\end{eqnarray}}
\def\begequarrs{\begin{eqnarray*}}
\def\endequarrs{\end{eqnarray*}}
\def\begarr{\begin{array}}
\def\endarr{\end{array}}
\def\begequ{\begin{equation}}
\def\endequ{\end{equation}}

\def\begdes{\begin{description}}
\def\enddes{\end{description}}
\def\begenu{\begin{enumerate}}
\def\begite{\begin{itemize}}
\def\endite{\end{itemize}}
\def\endenu{\end{enumerate}}

\def\lef[{\left[\begin{array}}
\def\rig]{\end{array}\right]}

\def\begcen{\begin{center}}
\def\endcen{\end{center}}
\def\begrem{\begin{remark}\rm}
\def\endrem{\end{remark}}
\def\begdef{\begin{definition}}
\def\enddef{\end{definition}}
\def\begpro{\begin{proposition}}
\def\endpro{\end{proposition}}
\def\begfac{\begin{fact}}
\def\endfac{\end{fact}}
\def\begass{\begin{assumption}}
\def\endass{\end{assumption}}
\def\begsubequ{\begin{subequations}}
\def\endsubequ{\end{subequations}}

\def\L2e{{\cal L}_{2e}}

\def\max{{\mbox{max}}}

\begin{document}

\title{Practical Consideration of Power Shaping Control for DC-DC Converters with a Class of Nonlinear Load}

\author{Wei He, Xueya Liu, and Shuai Zhang
\thanks{W. He, X. Liu and S. Zhang are with the School of Automation, Nanjing University of Information Science \& Technology, 210044  Nanjing, China}
}

\maketitle

\begin{abstract}
In this paper,  we extend the recently proposed power shaping based output feedback control (PS-OFC) scheme for three DC-DC converters including buck converter, boost converter and buck-boost converter to the practical consideration when the current dynamic is perturbed by a constant disturbance. It is said that this scenario may be obvious in applications where parasitic resistance and input voltage uncertainty affect the dynamic. Our main contribution is that two schemes are proposed by considering an integral action around tracking error to further improve the robustness. First, an outer-loop integral reference generator is designed for the inner-loop PS-OFC to provide a dynamic virtual reference, which presents a tailored offset for reducing the influence of the disturbance on the system. In the case, dual-loop control structure is formed. Second, an integral action is added to the PS-OFC to improve the robustness. Moreover, the stability analysis of closed-loop systems under two schemes is conducted on the basis of small signal models. Finally, the experiment study for three converters is performed to assess the performance of the schemes by testing gain sensitivity and robustness.
\end{abstract}


\section{Introduction}\label{sec1}

\begin{figure}
\centering
\includegraphics[scale=0.26]{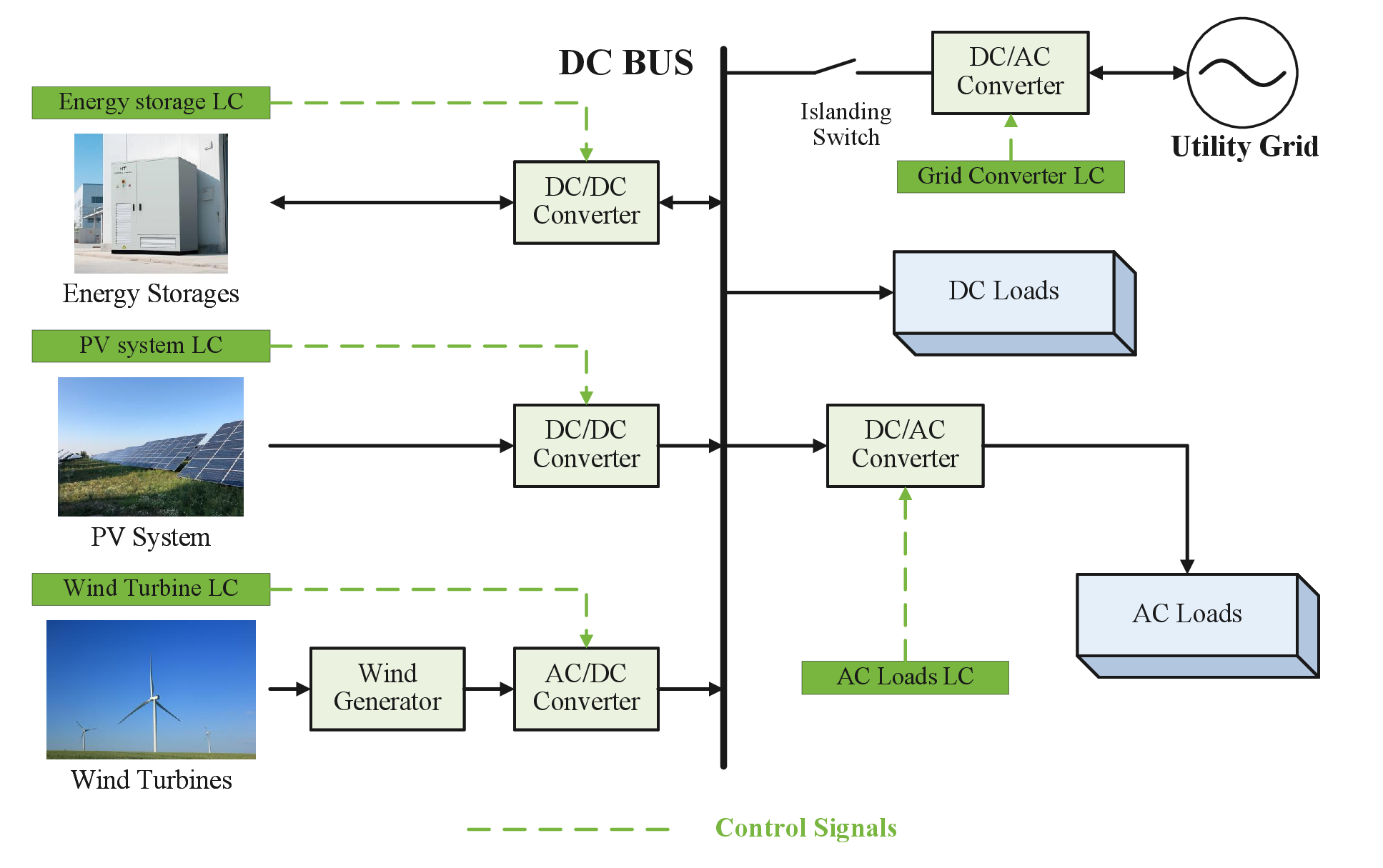}
\caption{A typical structure of DC microgrid.}
\label{dc_microgrid}
\end{figure}

Along with rapid development of renewable energy technology and DC electrical equipment‌, the requirement of high-efficiency conversion and high-accuracy voltage regulation is increasingly prominent \cite{Xu2020}. DC-DC converters are regarded as an indispensable device of power conversion, which is usually adopted to regulate the voltage of DC ports for practical applications \cite{Hossain2018}. Their application situation in DC microgrid is shown in Fig.  \ref{dc_microgrid} \cite{Ismail2021}. Note that the performance of the converters control certainly affects the power quality of power system.  The dynamics of DC-DC converters are highly nonlinear and their circuit parameters are uncertain \cite{cengelci2022fractional, Moreschini2026,11123574}. Hence, the design of a high performance controller with the advantage of easy implementation is urgently required for them \cite{zhang2026control}.

For classical resistance load, many methods have been proposed to improve the converters performance from different aspects, see \cite{5175285,Sira-Ramírez2006,6156486}.  For constant power load (CPL) with the property of negative impedance, some results in \cite{AHMADI2026112629,HE2021104891,SINGH2017407,HE2022105237,8902049} are reported to stabilize the systems and then achieve adaptive and output feedback schemes. For nonlinear ZIP (constant impedance, constant current, and constant power) loads, some passivity based approaches are devised to regulate output voltage of the systems nicely, see \cite{9812740,NAHATA2020108770,11371681,9144001,9029657,10643649}. For a class of nonlinear load, the control tasks are challenging. In \cite{He2024}, an advanced power shaping based output feedback control (PS-OFC) is proposed to regulate output voltage of three converters feeding a class of nonlinear load, which includes buck converter, boost converter and buck-boost converter. Unlike existing methods, its merits are given as follows.
\begin{itemize}
\item  The implementation of the proposed controller only needs the measurement of output voltage without designing an adaptive state observer.
\item  The controller captures a simple structure, which is insensitive to the parameters of load, inductor and capacitance. Moreover, there is only one tuning gain.  
\end{itemize}
The requirement of the PS-OFC is that the systems should be accurately modeled as the equations \cite[eqs. (1), (18), (24)]{He2024}, in which the dynamics including parasitic resistance are ignored. This case is certainly reasonable for the ‌low power loss devices and its control performance is satisfied. However,
for high power loss  occasions, above assumption may be no longer satisfied, which implies that the models in \cite{He2024} may be invalid \cite{Son2011}. In the case, the systems under the PS-OFC may display a small steady state error due to the influence of unmodeled dynamics. In general, a large control gain can be selected to reduce it. But, additional analysis is needed to reduce steady state error caused by unmodeled dynamics for providing a better robustness. The problem generally proceeds the following three solutions.
\begin{itemize}
\item [\textbf{S1}] Similar to the results in \cite{He2018,Hassan2020,Hassan2018,He2022w}, an observer can be intuitively designed to online estimate the disturbance of current dynamics, in which unmodeled dynamics are modeled as lumped disturbance. However, it should be assumed that the current is measurable. Besides an extended state observer may be devised to estimate the disturbance and current simultaneously by assuming that load function should be exactly known.  A generalized parameter estimation-based observer technique in \cite{Ortega2021, Bobtsov2022}  may be adopted to design an adaptive state observer but a very weak excitation condition should be constructed for easily satisfying in practical application. In the case, the employment of several tools may inevitably result in that the designs are complicated. Moreover, the consideration of disturbance may complicate the solving of matching equation.
\item [\textbf{S2}] Borrowing the result in \cite{Donaire2009,Tomassini2017},  an integral action around output that
are not necessarily passive may be added for eliminating the influence of the disturbances by considering a coordinate transformation (or without coordinate transformation, see \cite{ferguson2017integral}). Note that large signal stability can be ensured here and the closed loop has a port-Hamiltonian form. However, its construction is needed to further explore especially for such highly nonlinear systems. Besides, it may be difficult to obtain an output feedback scheme due to the complexity for solving of this matching equation.
\item [\textbf{S3}] From the view of practical consideration, a very  common operation is that an integral action around tracking error of output voltage can be considered to further improve the robustness, see \cite{ROSA2021106545,Son2011},  and then still preserve the characteristic of output feedback for PS-OFC. 
\end{itemize}

In this article, research work we are conducting intends to face ﻿practical consideration. Hence, along with the line \textbf{S3},  main contributions are summarized as follows.
\begin{itemize}
\item [\textbf{C1}] An outer-loop integral reference generator is designed for three converters to provide a dynamic virtual reference, which is introduced to replace the actual desired value in the inner-loop PS-OFC of  \cite{He2024}. Note that it  is able to generate a tailored offset for reducing the influence of some disturbance on tracking performance. Hence, dual-loop control structure is formed. Moreover, the stability analysis of closed-loop system is conducted by using local linearization technique.
\item [\textbf{C2}] For three converters, an integral action around tracking error of output voltage is added to the PS-OFC. In the experiment study of \cite{He2024}, an integral action with a small gain has been added in some cases by checking tracking performance but its stability analysis is not given. Our contribution of this paper is that the stability analysis of closed-loop system is done to give sufficient condition. This is certainly important for guiding the selection of the gains in practical consideration.
\item [\textbf{C3}] The experiment study of three converters under two proposed schemes is carried out to assess the performance. The gain sensitivity and robustness are tested via the setups based on a CPU unit--TMS320F28335. Besides, the experimental comparison among the proposed schemes, PS-OFC with small gain and PS-OFC with large gain is conducted.
\end{itemize}

The remaining of this article is organized as follows. Section \ref{sec2}
presents the model of buck-boost converter and problem formulation. Besides, two schemes are proposed to further improve the robustness performance of the PS-OFC by considering an integral action. In Sections \ref{sec3} and \ref{sec4}, same works are carried out for the boost converter and buck converter respectively. The experimental results of three converters are provided in Section \ref{sec5}. Finally, Section \ref{sec6} concludes this article.

\section{Buck-Boost Converter}\label{sec2}

\subsection{The system model}\label{sec2-A}
\begin{figure}
\centering
\includegraphics[scale=0.31]{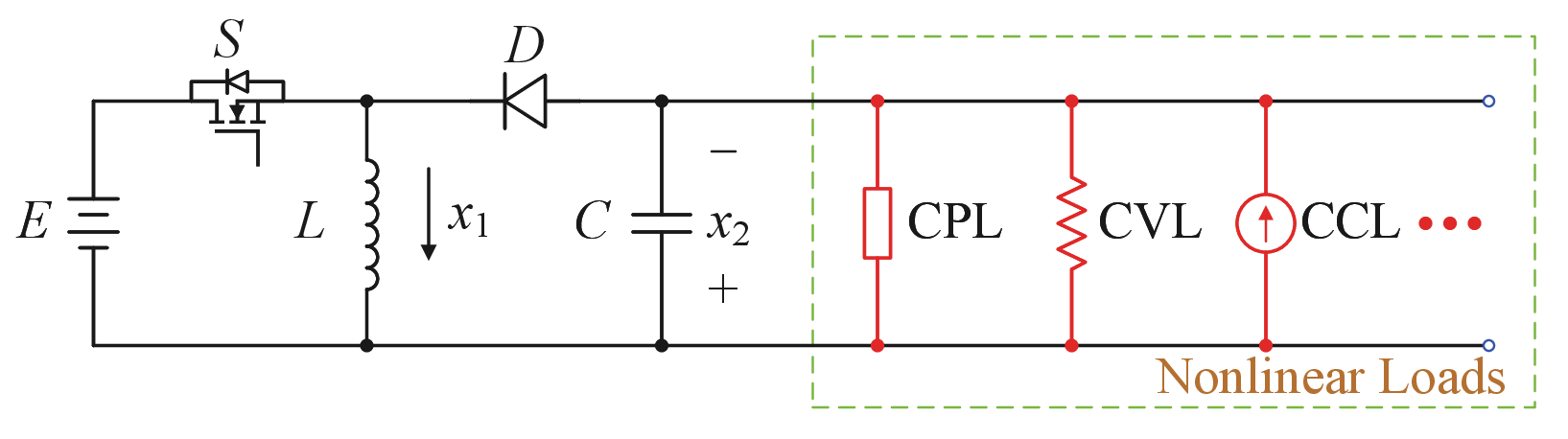}
\caption{The circuit topology of buck-boost converter with nonlinear loads.}
\label{buck-Boost}
\end{figure}
The circuit topology of buck-boost converter feeding a class of nonlinear load is shown Fig. \ref{buck-Boost}.  Assuming that the converter works in continuous current mode‌ (CCM),  its average model can be given by \cite{Sira-Ramírez2006}
\begin{equation}\label{eq:bb-model}
\begin{cases}
L\dot x_1=-ux_2+(1-u)E+d,\\
C\dot x_2=ux_1-q(x_2).
\end{cases}
\end{equation}
where $x_1$ is inductor current, $x_2$ is output voltage, $L$ is inductor, $C$ is capacitance, $E$ is input voltage, $\mu \in (0,1)$ is duty ratio, $q(x_2)>0$ is load function,  control input $u$ is defined as $u:=1-\mu$, $d$ is constant disturbance. For a desired value $x_{2\star}$, the equilibrium points are calculate‌d as follows
\begin{align}
u_{\star}&=\frac{E+d}{x_{2\star}+E}\label{ustar},\\
x_{1\star}&=\frac{q(x_{2\star})}{u_{\star}}
\end{align}
In practical consideration, $u_\star$ should be in the set $u_\star \in (0,1)$, which means that $-E<d<x_{2\star} $.

\subsection{Problem formulation}
The control objective is to drive the output voltage $x_2$ to desired value $x_{2\star}$. In \cite[eq. (19)]{He2024}, a PS-OFC scheme for buck-boost converter is proposed as
\begin{equation}\label{oriuu}
u=\frac{Ek}{2Ex_2+(k-2E)x_{2\star}+Ek}
\end{equation}
where $\nabla_{x_2} q(x_2):=\partial q(x_2)/\partial x_2>0, k>\max \{2E, E+\frac{2}{\sqrt{Ex_{2\star}}}\}$ should be satisfied. Here, its saturation property is not considered. In \cite{He2024}, the unmodeled dynamics such as parasitic resistance‌ are ignored. In other word, it is assumed that the dynamics of the converter can be exactly described as the model \eqref{eq:bb-model} with $d=0$. It is noted that the control performance under \eqref{oriuu} is satisfied for the ‌low power loss devices. However, for high power loss occasions, this assumption may be not satisfied since unmodeled dynamics can not be neglected. This means that the model is no longer valid.  Hence, a constant disturbance $d$ consisting of unmodeled dynamics and other parameter uncertainty is considered in current dynamic. Then, the control task is to regulate the state $x_2$ around the desired value $x_{2\star}$ with the disturbance $d$. Main objective of this paper is to further improve the robustness of the controller \eqref{oriuu}. Towards this end, two solutions are proposed with the consideration of an integral action.

\subsection{PS-OFC with an integral reference generator}\label{2-c}
Here, a dynamic virtual reference is generated by an outer-loop integral action around tracking error of output voltage, which contains desired value $x_{2\star}$  plus an offset.  The offset is to eliminate the influence of the disturbance on the equilibrium. Then,  the dynamic virtual reference is introduced to replace the $x_{2\star}$ of the PS-OFC \eqref{oriuu}.
\begin{proposition}\label{prop:bb-ref}
Consider the system \eqref{eq:bb-model}. A PS-OFC with an integral reference generator (PS-OFC+IRG) is designed as 
\begin{align}
\dot\xi&=x_2-x_{2\star},\label{eq:bb-ref-int}\\
u&=\frac{Ek}{2Ex_2+(k-2E)\underbrace{(-k_I\xi)}_{\bar x_2}+Ek}\label{oriu}
\end{align}
with $\xi_\star=\frac{Er(2x_{2\star}+k)-EkS}{Hr}$, where $-k_I\xi: =\bar x_2$ is defined as a dynamic virtual reference driven by the regulation error and $H=(k-2E)k_I$.
If
\begin{equation}\label{eq:bb-ref-gain}
\begin{cases}
k>2S,\\
0<k_I<
\frac{rE\omega(k-2r)}
{(k-2E)[Cr^2+LSq(x_{2\star})\omega]}
\end{cases}
\end{equation}
where
$\omega:=\nabla_{x_2} q(x_{2})|_{x_{2\star}}+\frac{2rq(x_{2\star})}{kS}>0$, $r:=E+d, S:=x_{2\star}+E, 0<r<S$, 
then the equilibrium of closed-loop system under the controller  \eqref{eq:bb-ref-int}, \eqref{oriu} is locally asymptotically stable.
\end{proposition}
\textit{\textit{Proof:}}
Substituting the controller \eqref{eq:bb-ref-int}, \eqref{oriu} into the model \eqref{eq:bb-model} obtains closed-loop system
\begin{equation}\label{eq:bb-ref-loop}
\dot { \bm x}=f( { \bm x})=
\begin{pmatrix}
\dfrac1L\left(r-\dfrac{Ek(x_2+E)}{D}\right)\\
\dfrac1C\left(\dfrac{Ekx_1}{D}-q(x_2)\right)\\
x_2-x_{2\star}
\end{pmatrix}.
\end{equation}
where $ { \bm x}=[ x_1~ x_2~\xi]^\top$, $r=E+d$, $D=2Ex_2-H\xi+Ek, H=(k-2E)k_I$. 
To analyze the stability under the controller,  the closed-loop system \eqref{eq:bb-ref-loop} is linearized at the equilibrium.
Defining $u_{x_1}=\partial u/\partial x_1$, $u_{x_2}=\partial u/\partial x_2$, and
$u_\xi=\partial u/\partial\xi$. From $u=Ek/D$, we obtain
\[
u_{x_1}=0,\qquad
u_{x_2}=-\frac{2E^2k}{D^2},\qquad
u_\xi=\frac{EkH}{D^2}.
\]
Taking the partial derivatives of \eqref{eq:bb-ref-loop} yields the Jacobian matrix
\begin{equation}\label{eq:J1}
\nabla f( { \bm x})=
\begin{pmatrix}
0&-\dfrac{u+(x_2+E)u_{x_2}}L&-\dfrac{(x_2+E)u_\xi}L\\[1mm]
\dfrac uC&\dfrac{x_1u_{x_2}-\nabla_{x_2}q(x_2)}C&\dfrac{x_1u_\xi}C\\[1mm]
0&1&0
\end{pmatrix}.
\end{equation}
Borrowing the equations \eqref{ustar} and \eqref{oriu}, one yields
\begin{align} \label{xistar}
\xi_\star=\frac{Er(2x_{2\star}+k)-EkS}{Hr}
\end{align} 
where $S=x_{2\star}+E$.
Evaluating the Jacobian matrix \eqref{eq:J1} at the equilibrium obtains
\begin{equation}\label{eq:A1}
\nabla f({\bm x})|_{{\bm x}={\bm x}_\star}=
\begin{pmatrix}
0&\dfrac{r(2r-k)}{LkS}&-\dfrac{Hr^2}{LEkS}\\[1mm]
\dfrac r{CS}&-\dfrac{\omega}C&\dfrac{Hrq(x_{2\star})}{CEkS}\\[1mm]
0&1&0
\end{pmatrix}.\nonumber
\end{equation}
Its characteristic polynomial is given by
\[
\det(\lambda I_3-\nabla f({\bm x})|_{{\bm x}={\bm x}_\star})=\lambda^3+a_2\lambda^2+a_1\lambda+a_0,
\]
where $I_3$ is a $3 \times 3$ identity matrix,
\begin{equation}\label{eq:coef1}
\begin{aligned}\nonumber
a_2&=\frac{\omega}C,\qquad a_0=\frac{Hr^3}{CLEkS^2},\\
a_1&=\frac{r^2(k-2r)}{CLkS^2}
-\frac{Hrq(x_{2\star})}{CEkS}.
\end{aligned}
\end{equation}
By the Routh--Hurwitz criterion, $\nabla f({\bm x})|_{{\bm x}={\bm x}_\star}$ is Hurwitz as long as the following conditions hold
\begin{equation}\label{eq:routh1}
a_2>0,\qquad a_0>0,\qquad a_2a_1-a_0>0.
\end{equation}
 Since $\omega>0, H>0, r>0$, then $a_2>0, a_0>0$ are satisfied. Besides, one obtains
\begin{equation}\label{eq:delta1}
\begin{aligned}
a_2a_1-a_0
=&\frac r{C^2LEkS^2}\Bigl\{Er\omega(k-2r)\\
&\hspace{8mm}-H[Cr^2+LSq(x_{2\star})\omega]\Bigr\}.
\end{aligned}\nonumber
\end{equation}
Hence, based on some simple calculations, $H[Cr^2+LSq(x_{2\star})\\ \omega]<Er\omega(k-2r)
$ implies $a_2a_1-a_0>0$. Finally, the sufficient condition \eqref{eq:bb-ref-gain} is obtained by substituting $H=(k-2E)k_I$.
Therefore, $\nabla f({\bm x})|_{{\bm x}={\bm x}_\star}$ is Hurwitz, which ensures the equilibrium of closed-loop system is locally asymptotically stable by using Lyapunov’s first method \cite{Zadeh2008}.

\begin{figure}
\centering
\includegraphics[scale=0.26]{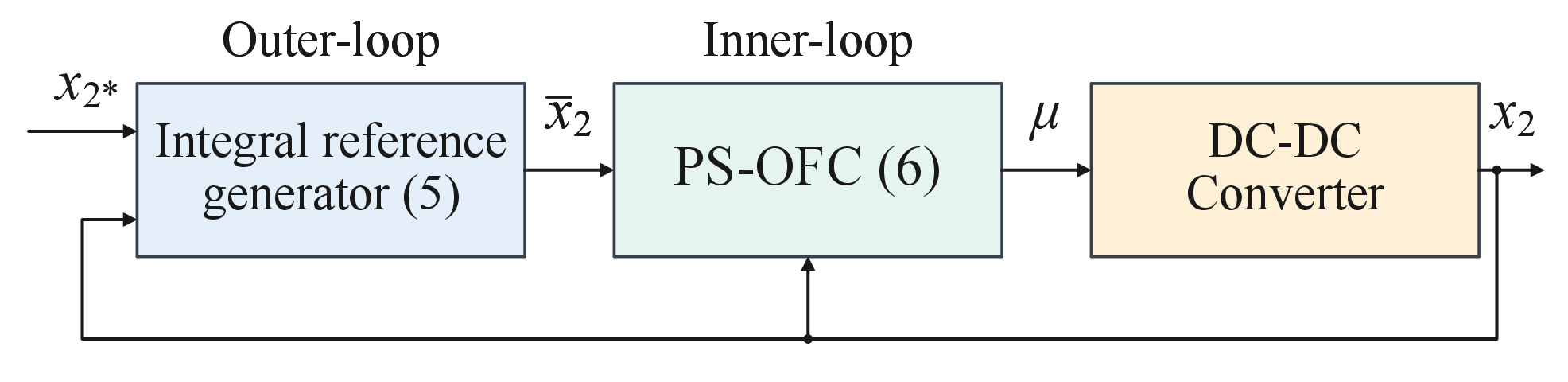}
\caption{The dual-loop block diagram of PS-OFC+IRG.}
\label{control_process}
\end{figure}

The dual-loop block diagram of PS-OFC+IRG is shown in Fig. \ref{control_process}.

\subsection{PS-OFC with an integral action}\label{sec2-d}
Here, we add an integral action around the tracking error to the controller \eqref{oriuu} for improving the robustness. Moreover, the stability analysis is given.
\begin{proposition}\label{prop:bb-add}
Consider the system \eqref{eq:bb-model}. A PS-OFC with an integral action (PS-OFC+IA) is designed as
\begin{equation}\label{eq:bb-add-control}
\begin{cases}
\dot\xi&=x_2-x_{2\star},\\
u&=\frac{Ek}{2Ex_2+(k-2E)x_{2\star}+Ek}-k_I\xi
\end{cases}
\end{equation}
with 
$
\xi_\star =-\frac d{k_I(x_{2\star}+E)}.
$
If the following condition holds
\begin{equation}\label{eq:bb-add-gain}
\begin{cases}
k>2E^2/r,\\
-\frac{\omega r^2(kr-2E^2)}
{kS^2[Cr^2+LSq(x_{2\star})\omega]}<k_I<0,
\end{cases}
\end{equation}
where $r=E+d, S=x_{2\star}+E, \omega=\nabla_{x_2} q(x_{2})|_{x_{2\star}}+2E^2q(x_{2\star})/(krS)>0, 0<r<S$,
then the equilibrium of closed-loop system is locally asymptotically stable.
\end{proposition}
\textit{\textit{Proof:}}
Substituting the controller \eqref{eq:bb-add-control} into \eqref{eq:bb-model} gets the closed-loop system
\begin{equation}\label{eq:bb-add-loop}
\dot {\bm x}=f({\bm x})=
\begin{pmatrix}
\dfrac1L\left[r-\dfrac{Ek(x_2+E)}{D}+k_I\xi(x_2+E)\right]\\[2mm]
\dfrac1C\left[\dfrac{Ekx_1}{D}-k_I\xi x_1-q(x_2)\right]\\[2mm]
x_2-x_{2\star}
\end{pmatrix}.\nonumber
\end{equation}
where ${ \bm x}=[ x_1~ x_2~\xi]^\top, D=2Ex_2+(k-2E)x_{2\star}+Ek$.
The Jacobian matrix is expressed as
\begin{equation}\label{eq:bb-add-jac}
\nabla f({\bm x})=
\begin{pmatrix}
0&-\dfrac{u+(x_2+E)u_{x_2}}L&-\dfrac{(x_2+E)u_\xi}L\\[1mm]
\dfrac uC&\dfrac{x_1u_{x_2}-\nabla_{x_2}q(x_2)}C&\dfrac{x_1u_\xi}C\\[1mm]
0&1&0
\end{pmatrix}\nonumber
\end{equation}
where
$
u_{x_2}=-\frac{2E^2k}{D^2},
u_\xi=-k_I.
$
One yields
\begin{equation}\label{eq:A4}
\nabla f({\bm x})|_{{\bm x}={\bm x}_\star}=
\begin{pmatrix}
0&\dfrac{2E^2-kr}{LkS}&\dfrac{k_IS}L\\[1mm]
\dfrac r{CS}&-\dfrac{\omega}C&-\dfrac{k_Iq(x_{2\star})S}{Cr}\\[1mm]
0&1&0
\end{pmatrix}\nonumber
\end{equation}
with characteristic polynomial $\lambda^3+a_2\lambda^2+a_1\lambda+a_0$, where
\begin{equation}\label{eq:coef4}
\begin{aligned}
a_2&=\frac{\omega}C,\qquad a_0=-\frac{k_Ir}{CL},\\
a_1&=\frac{r(kr-2E^2)}{CLkS^2}
+\frac{k_Iq(x_{2\star})S}{Cr}.
\end{aligned}
\end{equation}
Since $\omega>0$, $r>0$, and $k_I<0$, we have $a_2>0$ and $a_0>0$.
Using the definitions \eqref{eq:coef4} obtains
\begin{equation}\label{eq:delta4}
\begin{aligned}
a_2a_1-a_0
={}&\frac1{C^2LkS^2r}\Bigl\{\omega r^2(kr-2E^2)\\
&\quad+k_IkS^2[Cr^2+LSq(x_{2\star})\omega]\Bigr\}>0
\end{aligned}\nonumber
\end{equation}
as long as the condition \eqref{eq:bb-add-gain} holds.
Therefore, $\nabla f(x)|_{x=x_\star}$ is Hurwitz by the Routh--Hurwitz criterion.
The equilibrium of closed-loop system is locally asymptotically stable by using Lyapunov’s first method \cite{Zadeh2008}.

\subsection{Discussion}
Some observations about the PS-OFC+IRG scheme in Section \ref{2-c} are given as follows.
\begin{itemize}
\item [\textbf{O1}] It is observed from the equation \eqref{xistar} that $-k_I\xi_\star=\bar x_{2\star}=x_{2\star}$ when $d=0$. Although $-k_I \xi_\star$ changes along with the variation of $d$ and $k$, it will generate a correct offset for reducing the influence of the disturbance on the system so that $x_2$ can converge to desired value $x_{2\star}$. Indeed,  we can define $\bar x_{2\star}:=x_{2\star}+\delta$, where $\delta$ is the offset for compensating the influence of the disturbance on the equilibrium. Note that $d=0$ implies $\delta=0$.  This implies that integral action has an ability of `learning' to correctly generate a tailored offset  $\delta$  to ensure that the output voltage $x_2$ is able to converge to desired value $x_{2\star}$ for some disturbance $d$.
\item [\textbf{O2}] From \eqref{eq:bb-ref-gain}, when the disturbance $d$ near the value $-E$, the upper bound of the gain $k_I$ may be very small since $r$ approaches to zero.  This means that the selection range of $k_I$ is very small. Although a small $k_I$ is chosen to ensure the stability, the transient may be poor. On the other hand,  when the disturbance $d$ near the value $x_{2\star}$, a relatively large $k$ is chosen to ensure the stability.  Since stability result is obtained by using local linearization method, the setting of initial values will also affect the stability, which corresponds to the selection of the gains.
\item [\textbf{O3}] It is observed from \eqref{eq:bb-ref-gain} that the selection of $k_I$ depends on the disturbance $d$. In general, we can choose an conservative gain for variable operation conditions to ensure the stability. If the required offset $\delta$ can be known in practical application, then the dynamic virtual reference $\bar x_2$ is known so that $r$ is determined by using the equation  \eqref{xistar}, which contributes to finely‌ confirm the range of $k_I$.
\item [\textbf{O4}] It is observed from the system model \eqref{eq:bb-model} that the disturbance in voltage dynamic is not considered but the disturbance of current dynamic is considered. Note that the disturbance in the voltage dynamic is mainly caused by load parameter uncertainty. It is seen that the PS-OFC \eqref{oriuu} does not rely on the information of load function. This implies that $u_\star$ is unchanged when there exists the reasonable variation of the load, which still ensures that the state $x_2$ can converge to the desired value $x_{2\star}$  by analyzing the current dynamic under the proposed scheme.
\end{itemize}
Some observations about the PS-OFC+IA scheme in Section \ref{sec2-d} are given as follows.
\begin{itemize}
\item [\textbf{O5}] Comparing \eqref{ustar} with \eqref{eq:bb-add-control}, it is seen that $-k_I \xi_\star$ is equal to $\frac{d}{x_{2\star}+E}$. This implies that integral action has an ability of `learning' to provide an output for compensating the influence of the disturbance $d$ on $u_\star$. This results in that $x_2$ still converges to the desired value $x_{2\star}$.
\item [\textbf{O6}] From \eqref{eq:bb-add-gain}, the selection of $k, k_I$ depends on the disturbance $d$. In practical consideration, a large $k$ can be chosen to ensure the stability and then improve the transient. Besides, a relatively small $|k_I|$  is selected to ensure the stability. However, the condition \eqref{eq:bb-add-gain} is still helpful to tune the control gains.
\item [\textbf{O7}]  It is seen that the stability results are constructed by using small signal models, which ensures that the equilibrium of closed-loop system around the equilibrium is asymptotically stable. Note that the nonlinear load $q(x_2)$ usually contains CPL, which means that $x_2>0$ should be defined for avoiding the singularity. In a word, the conservative situation is that the setting of initial values are near the equilibrium.
\end{itemize}


\section{Boost Converter}\label{sec3}
\subsection{The system model}
\begin{figure}
\centering
\includegraphics[scale=0.31]{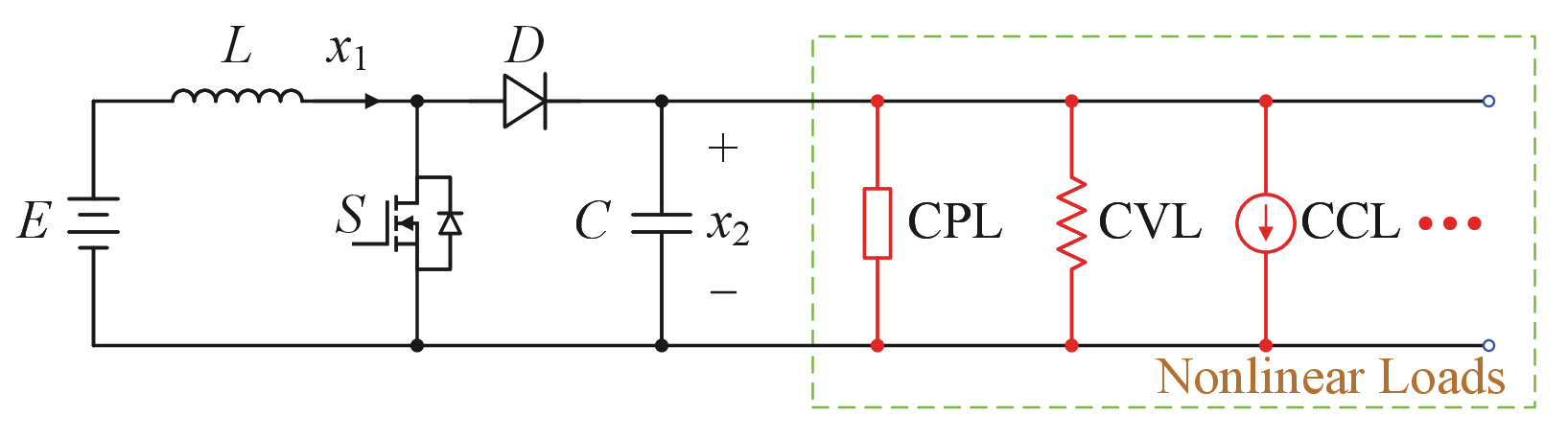}
\caption{The circuit topology of boost converter with nonlinear loads.}
\label{Boost}
\end{figure}

The circuit topology of boost converter feeding a class of nonlinear load is shown Fig. \ref{Boost}. Assuming it works on CCM, its average model is given by \cite{Sira-Ramírez2006}
\begin{equation}\label{eq:boost-model}
\begin{cases}
L\dot x_1=-ux_2+E+d,\\
C\dot x_2=ux_1-q(x_2).
\end{cases}
\end{equation}
The descriptions about the parameters and other variables of the system are same with  those in Section \ref{sec2-A}, which are omitted here. For a desired value $x_{2\star}$, the equilibriums are calculated as
\begin{align}
u_\star&=\frac{E+d}{x_{2\star}}\label{boostustar}\\
x_{1\star}&=\frac{q(x_{2\star})}{u_\star}
\end{align}
This implies that $-E<d<x_{2\star}-E$ is considered.

\subsection{Problem formulation}
When the disturbance $d$ is not considered, a PS-OFC for boost converter in \cite[eq. (2)]{He2024} is proposed as
\begin{equation}\label{eq:boost-ref-control}
u=\frac{Ek}{2Ex_2+(k-2E)x_{2\star}},
\end{equation}
where $k>2E$ and $\nabla_{x_2} q(x_{2})>0$. However, when the disturbance $d$ is considered,  there exists a steady state error of tracking error by analyzing the equations \eqref{boostustar} and \eqref{eq:boost-ref-control}. In the case, an integral action should be considered  in the controller \eqref{eq:boost-ref-control} to reduce the effect of the disturbance on the tracking performance.

\subsection{PS-OFC with an integral reference generator}
\begin{proposition}\label{prop:boost-ref}
Consider the system \eqref{eq:boost-model}. A PS-OFC+IRG is designed as
\begin{equation}\label{eq:boost-controller}
\begin{cases}
\dot\xi&=x_2-x_{2\star},\\
u&=\frac{Ek}{2Ex_2+(k-2E)\underbrace{(-k_I\xi)}_{\bar x_2}}
\end{cases}
\end{equation}
with 
$
\xi_\star=\frac{Ex_{2\star}(2r-k)}{Hr},
$
where $-k_I\xi: =\bar x_2$ is defined as  a dynamic virtual reference driven by the regulation error and $H=(k-2E)k_I$.
If the following condition holds
\begin{equation}\label{eq:boost-ref-gain}
\begin{cases}
k>2x_{2\star},\\
0<k_I<
\frac{rE\omega(k-2r)}
{(k-2E)[Cr^2+Lx_{2\star}q(x_{2\star})\omega]}
\end{cases}
\end{equation}
where $\omega =\nabla_{x_2} q(x_{2})|_{x_{2\star}}+2rq(x_{2\star})/(kx_{2\star})>0, r=E+d>0$,
then the equilibrium of closed-loop system is locally asymptotically stable.
\end{proposition}
\textit{\textit{Proof:}}
Substituting the controller \eqref{eq:boost-controller} into \eqref{eq:boost-model} obtains the closed-loop system
\begin{equation}\label{eq:boost-ref-loop}
\dot {\bm x}=f(\bm x)=
\begin{pmatrix}
\dfrac1L\left(r-\dfrac{Ekx_2}{D}\right)\\[2mm]
\dfrac1C\left(\dfrac{Ekx_1}{D}-q(x_2)\right)\\[2mm]
x_2-x_{2\star}
\end{pmatrix}\nonumber
\end{equation}
where ${ \bm x}=[ x_1~ x_2~\xi]^\top, D=2Ex_2-H\xi$.
The Jacobian matrix is given by
\begin{equation}\label{eq:J2}
\nabla f({\bm x})=
\begin{pmatrix}
0&-\dfrac{u+x_2u_{x_2}}L&-\dfrac{x_2u_\xi}L\\[1mm]
\dfrac uC&\dfrac{x_1u_{x_2}-\nabla_{x_2}q(x_2)}C&\dfrac{x_1u_\xi}C\\[1mm]
0&1&0
\end{pmatrix}.\nonumber
\end{equation}
where $
u_{x_2}=-\frac{2E^2k}{D^2},
u_\xi=\frac{EkH}{D^2}.
$
Evaluating the Jacobian matrix at the equilibrium is given by
\begin{equation}\label{eq:A2}
\nabla f({\bm x})|_{{\bm x}={\bm x}_\star}=
\begin{pmatrix}
0&\dfrac{r(2r-k)}{Lkx_{2\star}}&-\dfrac{Hr^2}{LEkx_{2\star}}\\[1mm]
\dfrac r{Cx_{2\star}}&-\dfrac{\omega}C&\dfrac{Hrq(x_{2\star})}{CEkx_{2\star}}\\[1mm]
0&1&0
\end{pmatrix},\nonumber
\end{equation}
Its characteristic polynomial is described as $\lambda^3+a_2\lambda^2+a_1\lambda+a_0$, where
\begin{equation}\label{eq:coef2}
\begin{aligned}
a_2&=\frac{\omega}C,\quad
a_0=\frac{Hr^3}{CLEkx_{2\star}^2},\\
a_1&=\frac{r^2(k-2r)}{CLkx_{2\star}^2}
-\frac{Hrq(x_{2\star})}{CEkx_{2\star}}.
\end{aligned}\nonumber
\end{equation}
Since $\omega>0, H>0, r>0$, we have $a_2>0$ and $a_0>0$. One yields
\[
\begin{aligned}
a_2a_1-a_0
={}&\frac r{C^2LEkx_{2\star}^2}\Bigl\{Er\omega(k-2r)\\
&\quad-H[Cr^2+Lx_{2\star}q(x_{2\star})\omega]\Bigr\}>0
\end{aligned}
\]
as long as the condition \eqref{eq:boost-ref-gain} holds.  Using the Lyapunov's first method obtains the stability result.

\subsection{PS-OFC with an integral action}
\begin{proposition}
Consider the system \eqref{eq:boost-model}. A PS-OFC+IA is designed as
\begin{equation}\label{eq:boost-add-control}
u=\frac{Ek}{2Ex_2+(k-2E)x_{2\star}}-k_I\xi
\end{equation}
with 
$
\xi_\star=-\frac d{k_Ix_{2\star}}.
$
If
\begin{equation}
\label{eq:bboost-add-gain}
\begin{cases}
k>2E^2/r,\\
-\frac{\omega r^2(kr-2E^2)}
{kx_{2\star}^2[Cr^2+Lx_{2\star}q(x_{2\star})\omega]}<k_I<0
\end{cases}
\end{equation}
holds, where $r=E+d, \omega=\nabla_{x_2} q(x_{2})|_{x_{2\star}}+2E^2q(x_{2\star})/(krx_{2\star})>0, 0<r<x_{2\star}$, 
then the equilibrium of closed-loop system is locally asymptotically stable.
\end{proposition}
\textit{\textit{Proof:}}
Substituting the controller \eqref{eq:boost-add-control} into \eqref{eq:boost-model} obtains the closed-loop system
\begin{equation}\label{eq:boost-add-loop}
\dot {\bm x}=f({\bm x})=
\begin{pmatrix}
\dfrac1L\left[r-\dfrac{Ekx_2}{D}+k_I\xi x_2\right]\\[2mm]
\dfrac1C\left[\dfrac{Ekx_1}{D}-k_I\xi x_1-q(x_2)\right]\\[2mm]
x_2-x_{2\star}
\end{pmatrix}.\nonumber
\end{equation}
where ${ \bm x}=[ x_1~ x_2~\xi]^\top$, $D=2Ex_2+(k-2E)x_{2\star}$.
The Jacobian matrix is
\begin{equation}\label{eq:J5}
\nabla f({\bm x})=
\begin{pmatrix}
0&-\dfrac{u+x_2u_{x_2}}L&-\dfrac{x_2u_\xi}L\\[1mm]
\dfrac uC&\dfrac{x_1u_{x_2}-\nabla_{x_2}q(x_2)}C&\dfrac{x_1u_\xi}C\\[1mm]
0&1&0
\end{pmatrix}\nonumber
\end{equation}
where $
u_{x_2}=-\frac{2E^2k}{D^2}, u_\xi=-k_I
$
and calculated under the equilibrium, which is given by
\begin{equation}\label{eq:A5}
\nabla f({\bm x})|_{{\bm x}={\bm x}_\star}=
\begin{pmatrix}
0&\dfrac{2E^2-kr}{Lkx_{2\star}}&\dfrac{k_Ix_{2\star}}L\\[1mm]
\dfrac r{Cx_{2\star}}&-\dfrac{\omega}C&
-\dfrac{k_Iq(x_{2\star})x_{2\star}}{Cr}\\[1mm]
0&1&0
\end{pmatrix},\nonumber
\end{equation}
Based on some simple calculation, the sufficient condition \eqref{eq:bboost-add-gain} ensures that $\nabla f({\bm x})|_{{\bm x}={\bm x}_\star}$ is Hurwitz and then the closed-loop system is locally asymptotically  stable.

The observations and control block diagram are similar to those of Section \ref{sec2},  which are omitted here.

\section{Buck Converter}\label{sec4}
\subsection{The system model}
\begin{figure}
\centering
\includegraphics[scale=0.31]{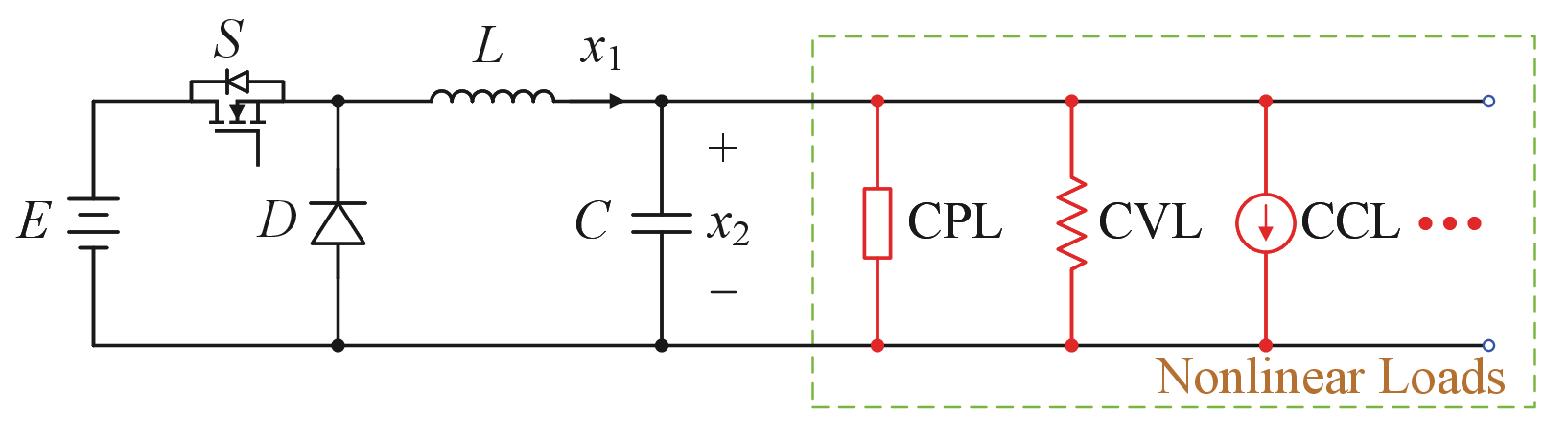}
\caption{The circuit topology of buck converter with nonlinear loads.}
\label{buck}
\end{figure}
The circuit topology of buck converter feeding a class of nonlinear load is shown Fig. \ref{buck}. Assuming it works on CCM, its average model is given by \cite{Sira-Ramírez2006}
\begin{equation}\label{eq:buck-model}
\begin{cases}
L\dot x_1=-x_2+uE+d,\\
C\dot x_2=x_1-q(x_2).
\end{cases}
\end{equation}
Different from the buck-boost and boost converters, control input $u\in(0,1)$ here denotes duty ratio. The descriptions about the parameters and other variables of the system are same with  those in Section \ref{sec2-A}, which are omitted here. For a desired value $x_{2\star}$, the equilibriums are calculated as
\begin{align}
u_\star&=\frac{x_{2\star}-d}{E}\\
x_{1\star}&=q(x_{2\star})
\end{align}
This implies that $x_{2\star}-E<d<x_{2\star}$ is considered.
\subsection{Problem formulation}
In \cite[eq. (25)]{He2024}, we propose a PS-OFC for buck converter given by
\begin{equation}\label{eq:buck-controller}
u=\frac{x_2-k}E+\frac{x_{2\star}(k-E)}{Ex_2}+1
\end{equation}
with the consideration of $d=0$, where $E<k<\frac{Ex_2\nabla_{x_2} q(x_{2})/x_{2\star}}{\frac{q(x_2)}{x_2}-\nabla_{x_2} q(x_{2})}$ and $0<\nabla_{x_2} q(x_{2}) \le q(x_2)/x_2$ are satisfied. In this paper, we will consider an integral action to eliminate the influence of the disturbance.
\subsection{PS-OFC with an integral reference generator}
\begin{proposition}\label{prop:buck-ref}
Consider the system \eqref{eq:buck-model}. A PS-OFC+IRG is designed as
\begin{equation}\label{eq:buck-ref-control}
\begin{cases}
\dot\xi&=x_2-x_{2\star},\\
u&=\frac{x_2-k}E+\frac{\overbrace{(-k_I\xi)}^{\bar x_2}(k-E)}{Ex_2}+1
\end{cases}
\end{equation}
with
$
\xi_\star=\frac{x_{2\star}(E+d-k)}{k_I(k-E)},
$
 where $-k_I\xi: =\bar x_2$ is defined as  a dynamic virtual reference driven by the regulation error.
If 
\begin{equation}\label{eq:buck-gain}
\begin{cases}
k>E+x_{2\star},\\
0<k_I<\frac{(k-E-d)\nabla_{x_2} q(x_{2})|_{x_{2\star}}}{C(k-E)},
\end{cases}
\end{equation}
hold,
then the equilibrium of closed-loop system is locally asymptotically stable.
\end{proposition}

\textit{\textit{Proof:}}
 The closed-loop system under the controller is given by
\begin{equation}\label{eq:buck-ref-loop}
\dot {\bm x}=f({\bm x})=
\begin{pmatrix}
\dfrac1L\left[E+d-k-\dfrac{k_I\xi(k-E)}{x_2}\right]\\[2mm]
\dfrac1C\left[x_1-q(x_2)\right]\\[2mm]
x_2-x_{2\star}
\end{pmatrix}\nonumber
\end{equation}
where ${ \bm x}=[ x_1~ x_2~\xi]^\top$.
The Jacobian matrix is given by
\begin{equation}\label{eq:J3}
\nabla f({\bm x})=
\begin{pmatrix}
0&\dfrac{-1+Eu_{x_2}}L&\dfrac{Eu_\xi}L\\[1mm]
\dfrac1C&-\dfrac{\nabla_{x_2}q(x_2)}C&0\\[1mm]
0&1&0
\end{pmatrix}\nonumber
\end{equation}
where $
u_\xi=-\frac{k_I(k-E)}{Ex_2},
u_{x_2}=\frac1E+\frac{k_I\xi(k-E)}{Ex_2^2}.$
We have
\begin{equation}\label{eq:A3}
\nabla f({\bm x})|_{\bm x={\bm x_\star}}=
\begin{pmatrix}
0&\dfrac{E+d-k}{Lx_{2\star}}&-\dfrac{k_I(k-E)}{Lx_{2\star}}\\[1mm]
\dfrac1C&-\dfrac{\nabla_{x_2} q(x_{2})|_{x_{2\star}}}C&0\\[1mm]
0&1&0
\end{pmatrix}\nonumber
\end{equation}
The condition \eqref{eq:buck-gain} ensures that $\nabla f(x)|_{\bm x={\bm x_\star}}$ is Hurwitz by the Routh--Hurwitz criterion. Hence, the equilibrium of closed-loop system is locally asymptotically stable.

\begin{table*}
\centering
\begin{minipage}[t]{0.33\textwidth}
\caption{Circuit parameters of buck-boost converter}
\label{tab:parameters-bb}
\centering
\begin{tabular}{ccc}
\hline\hline
Parameter & Value & Unit \\
\hline
$E$ & 24 & V \\
$L$ & 1 & mH \\
$C$ & 330 & $\mu$F \\
$R$ & 50, 60 & $\Omega$ \\
$P$ & 1.2, 1.8 & W \\
$x_{2\star}$ & {18, 23, 28} & V\\
\hline\hline
\end{tabular}
\end{minipage}\vspace{0.1cm}\hfill
\begin{minipage}[t]{0.32\textwidth}
\caption{Circuit parameters of boost converter}
\label{tab:parameters-boost}
\centering
\begin{tabular}{ccc}
\hline\hline
Parameter & Value & Unit \\
\hline
$E$ & 24 & V \\
$L$ & 1 & mH \\
$C$ & 330 & $\mu$F \\
$R$ & 50, 60 & $\Omega$ \\
$P$ & 1.2, 1.8 & W \\
$x_{2\star}$ & {28, 30, 32} & V\\
\hline\hline
\end{tabular}
\end{minipage}\hfill
\begin{minipage}[t]{0.33\textwidth}
\caption{Circuit parameters of buck converter}
\label{tab:parameters-buck}
\centering
\begin{tabular}{ccc}
\hline\hline
Parameter & Value & Unit \\
\hline
$E$ & 24 & V \\
$L$ & 1 & mH \\
$C$ & 330 & $\mu$F \\
$R$ & 50, 60 & $\Omega$ \\
$P$ & 1.2, 1.8 & W \\
$x_{2\star}$ & {18, 20, 22} & V\\
\hline\hline
\end{tabular}
\end{minipage}
\end{table*}

\subsection{PS-OFC with an integral action}
\begin{proposition}\label{prop:buck-add}
Consider the system \eqref{eq:buck-model}. A PS-OFC+IA is designed as
\begin{equation}\label{eq:buck-add-control}
\begin{cases}
\dot\xi&=x_2-x_{2\star},\\
u&=\frac{x_2-k}E+\frac{x_{2\star}(k-E)}{Ex_2}+1-k_I\xi
\end{cases}
\end{equation}
with
$
\xi_\star=\frac d{Ek_I}.
$
If 
\begin{equation}\label{eq:buck-ref-gain}
\begin{cases}
k>E,\\
0<k_I<\frac{(k-E)\nabla_{x_2} q(x_{2})|_{x_{2\star}}}{CEx_{2\star}},
\end{cases}
\end{equation}
hold,
then the equilibrium of closed-loop system is locally asymptotically stable.
\end{proposition}

\textit{\textit{Proof:}}
The closed-loop system under the controller is given by
\begin{equation}\label{eq:buck-add-loop}
\dot {\bm x}=f({\bm x})=
\begin{pmatrix}
\dfrac1L\left[E+d-k+\dfrac{x_{2\star}(k-E)}{x_2}-Ek_I\xi\right]\\[2mm]
\dfrac1C\left[x_1-q(x_2)\right]\\[2mm]
x_2-x_{2\star}
\end{pmatrix}\nonumber
\end{equation}
where ${ \bm x}=[ x_1~ x_2~\xi]^\top$.
The Jacobian matrix is given by
\begin{equation}\label{eq:J6}
\nabla f({\bm x})=
\begin{pmatrix}
0&\dfrac{-1+Eu_{x_2}}L&\dfrac{Eu_\xi}L\\[1mm]
\dfrac1C&-\dfrac{\nabla_{x_2}q(x_2)}C&0\\[1mm]
0&1&0
\end{pmatrix}\nonumber
\end{equation}
where $
u_\xi=-k_I,
u_{x_2}=\frac1E-\frac{x_{2\star}(k-E)}{Ex_2^2}.$
We have
\begin{equation}\label{eq:A6}
\nabla f({\bm x})|_{{\bm x}={\bm x}_\star}=
\begin{pmatrix}
0&-\dfrac{k-E}{Lx_{2\star}}&-\dfrac{Ek_I}L\\[1mm]
\dfrac1C&-\dfrac{\nabla_{x_2} q(x_{2})|_{x_{2\star}}}C&0\\[1mm]
0&1&0
\end{pmatrix}\nonumber
\end{equation}
The condition \eqref{eq:buck-ref-gain} that $\nabla f({\bm x})|_{{\bm x}={\bm x}_\star}$ is Hurwitz. The equilibrium of closed-loop system is locally asymptotically stable.

The observations and control block diagram are similar to those of Section \ref{sec2},  which are omitted here.

\begin{figure}[!htbp]
\centering
\includegraphics[scale=0.3]{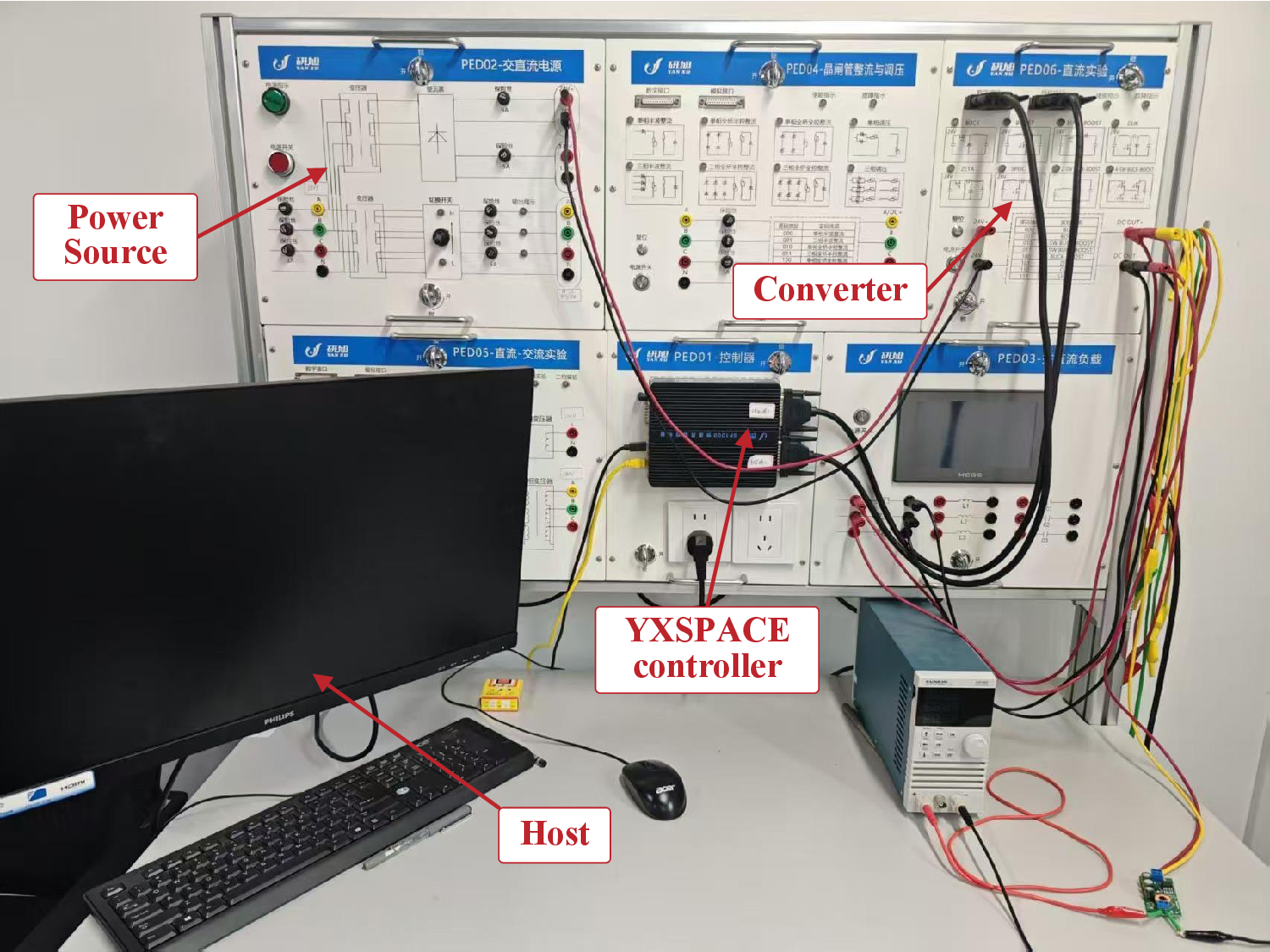}
\caption{A picture of the setup.}
\label{setup}
\end{figure}

\begin{figure}[!htbp]
\centering
\includegraphics[scale=0.8]{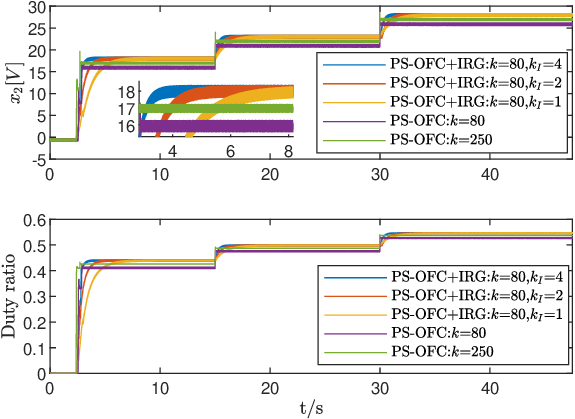}\\
{\small (a)}\\
\includegraphics[scale=0.8]{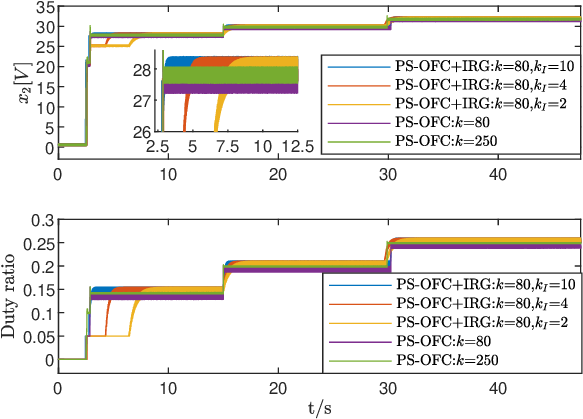}\\
{\small (b) }\\
\includegraphics[scale=0.8]{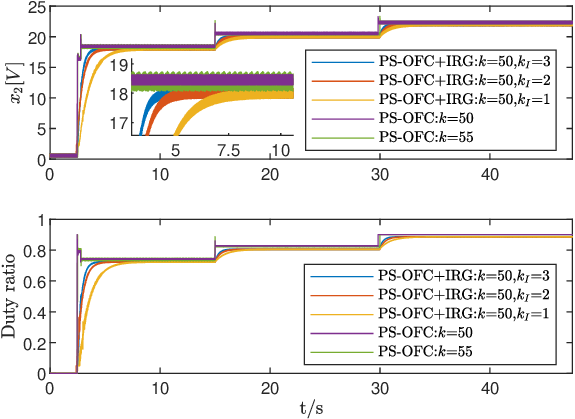}\\
{\small (c)}
\caption{Comparison among the proposed PS-OFC+IRG, PS-OFC with large gain, PS-OFC with small gain for different desired values $x_{2\star}$. (a) buck-boost converter, (b) boost converter, (c) buck converter.}
\label{fig:exp-ref-ki}
\end{figure}

\section{Experimental results}\label{sec5}
Experiment study of three converters is conducted to assess the performance of two schemes PS-OFC+IRG and PS-OFC+IA.
The experimental platform mainly consists of converter circuits and a YXSPACE digital controller based on CPU unit--TMS320F28335. A picture of the setup is shown in Fig. \ref{setup}. The considered load are a resistance load $R$ and a constant power load $P$, where $q(x_2)=x_2/R+P/x_2$ is defined. 
The algorithms of both controllers are implemented via MATLAB/Simulink, which are compiled into C codes and then loaded onto the digital controller.
The experimental parameters of three converters are listed in Tabs. \ref{tab:parameters-bb}, \ref{tab:parameters-boost}, \ref{tab:parameters-buck}.

\begin{figure}[!htbp]
\centering
\includegraphics[scale=0.8]{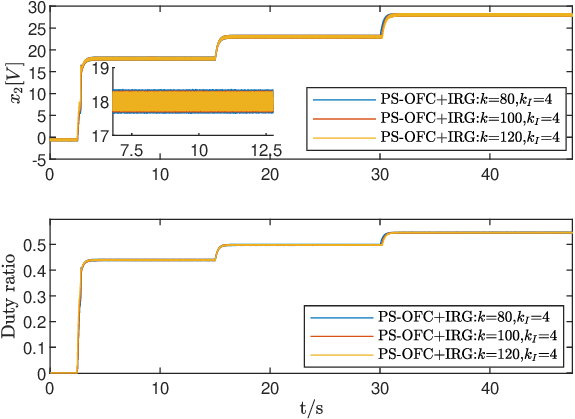}\\
{\small (a) }\\
\includegraphics[scale=0.8]{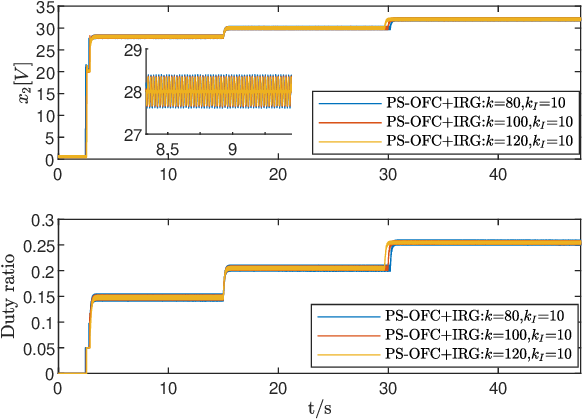}\\
{\small (b) }\\
\includegraphics[scale=0.8]{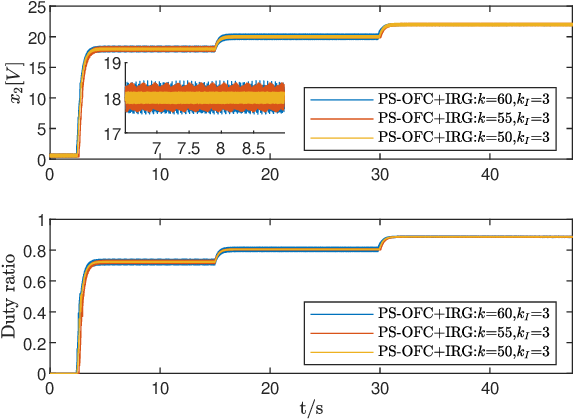}\\
{\small (c) }
\caption{Comparison among three converters under the proposed PS-OFC+IRG with different $k$. (a) buck-boost converter, (b) boost converter, (c) buck converter.}
\label{fig:exp-ref-k}
\end{figure}

\begin{figure}[!htbp]
\centering
\includegraphics[scale=0.8]{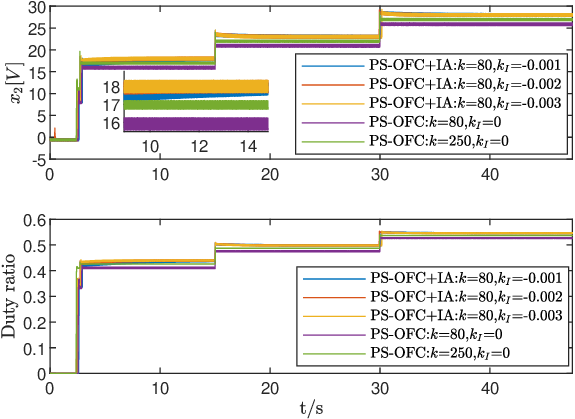}\\
{\small (a) }\\
\includegraphics[scale=0.8]{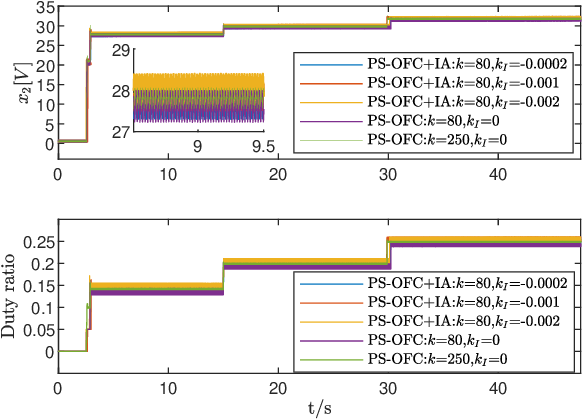}\\
{\small (b) }\\
\includegraphics[scale=0.8]{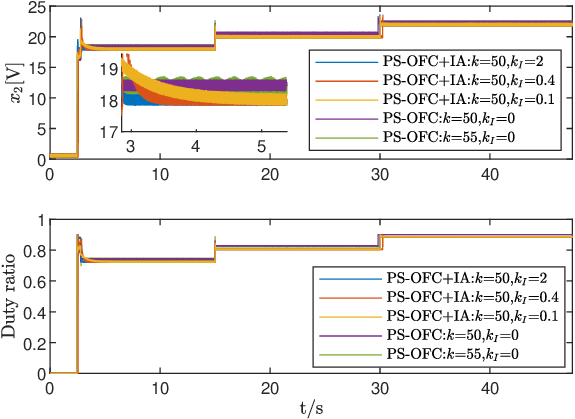}\\
{\small (c)}
\caption{Comparison of the proposed PS-OFC+IA, PS-OFC with large gain, PS-OFC with small gain for different desired values $x_{2\star}$. (a) buck-boost converter, (b) boost converter, (c) buck converter.}
\label{fig:exp-add-ki}
\end{figure}
\subsection{Gain sensitivity test}
\begin{figure}[!htbp]
\centering
\includegraphics[scale=0.8]{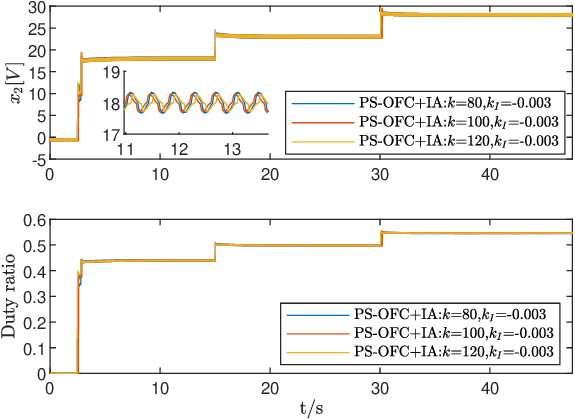}\\
{\small (a) }\\
\includegraphics[scale=0.8]{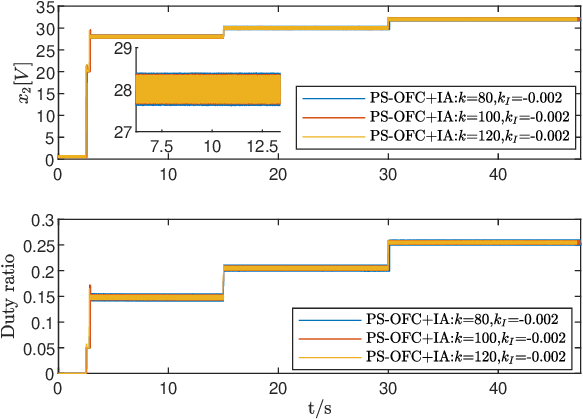}\\
{\small (b)}\\
\includegraphics[scale=0.8]{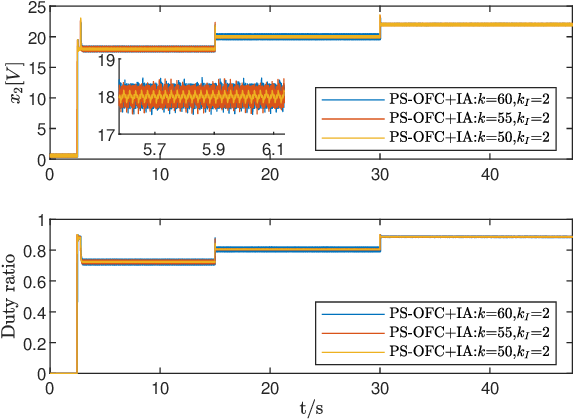}\\
{\small (c)}
\caption{Comparison of the proposed PS-OFC+IA for different $k$. (a) Buck-boost converter, (b) boost converter, (c) buck converter.}
\label{fig:exp-add-k}
\end{figure}

Here, different gains under both schemes are chosen to assess the tracking performance for three converters. The gain set of the PS-OFC+IRG scheme for three converters are given as follows.
\begin{itemize}
\item  Buck-boost converter, the set of $k$ is $\{80, 100, 120\}$, the set of $k_I$ is $\{1, 2, 4\}$.
\item  Boost converter, the set of $k$ is $\{80, 100, 120\}$, the set of $k_I$ is $\{2,  4, 10\}$.
\item  Buck converter, the set of $k$ is $\{50, 55, 60\}$, the set of $k_I$ is $\{1, 2, 3\}$.
\end{itemize}
Two step changes of desired value $x_{2\star}$ is considered to assess the tracking performance.
It changes from $18$~V to $23$~V and then to $28$~V for buck-boost converter. For boost converter, it changes from $28$~V to $30$~V and then to $32$~V and varies from $18$~V to $20$~V and then to $22$~V for buck converter. The experimental results are shown in Figs. \ref{fig:exp-ref-ki} and \ref{fig:exp-ref-k}. As seen from Fig. \ref{fig:exp-ref-ki}, for the PS-OFC, a small $k$ may cause a  steady state error but it can be effectively reduced by selecting a relatively large one.  A large $k_I$ for the PS-OFC+IRG will obviously accelerate the convergence. Note that the steady state error can be completely eliminated for different $k_I$, which shows a nice robustness. It is seen from Fig. \ref{fig:exp-ref-k} that the selection of $k$ may not obviously affect the transient. Here, the current protection mechanism
 of the used setup limits its range.
The gain set of the PS-OFC+IA scheme for three converters are given as follows.
\begin{itemize}
\item  Buck-boost converter, the set of $k$ is $\{80, 100, 120\}$, the set of $k_I$ is $\{-0.001, -0.002, -0.003\}$.
\item  Boost converter, the set of $k$ is $\{80, 100, 120\}$, the set of $k_I$ is $\{0, -0.0002, -0.001, -0.002\}$.
\item  Buck converter, the set of $k$ is $\{50, 55, 60\}$, the set of $k_I$ is $\{0.1, 0.4, 2\}$.
\end{itemize}
The experimental results for three converters under the PS-OFC+IA and PS-OFC are revealed in Figs. \ref{fig:exp-add-ki} and  \ref{fig:exp-add-k}. Similarly,  a large $|k_I|$ will have a nice transient for the PS-OFC+IA. Selecting different $k_I$ can effectively eliminate steady state error. For the PS-OFC,  a relatively larger $k$ will obtain a smaller steady state error. Another observation is that the setup of buck-boost converter has a relatively large power loss while the setups of boost converter and buck converter have a very small one. This implies that the dynamics of latter two converters‌ can be described as the models without the need of considering the disturbance $d$. A PS-OFC can be used to stablilize the systems for convenience. In other words, whether to add the integral action depends on the tracking performance.

\begin{figure}[!htbp]
\centering
\includegraphics[scale=0.8]{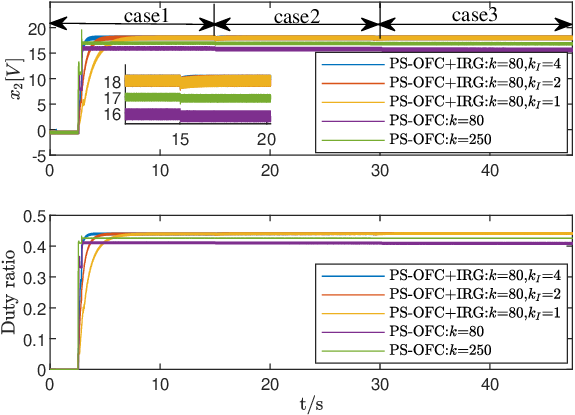}\\
{\small (a) }\\
\includegraphics[scale=0.8]{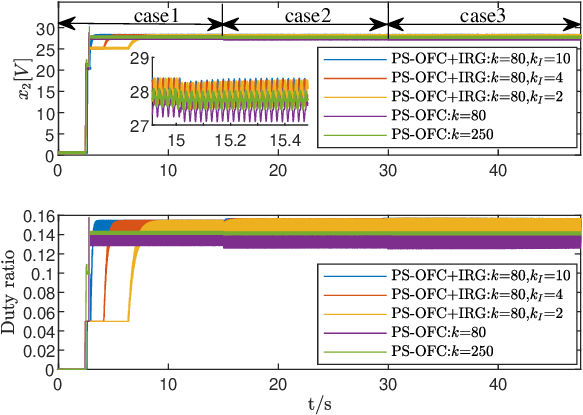}\\
{\small (b) }\\
\includegraphics[scale=0.8]{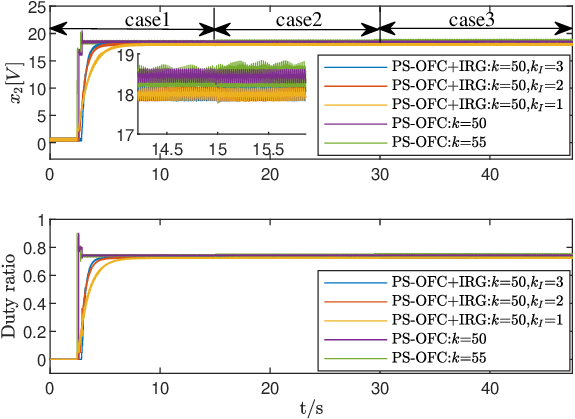}\\
{\small (c)}
\caption{Comparison of the proposed PS-OFC+IRG, PS-OFC with large gain, PS-OFC with small gain for different load parameters. (a) Buck-boost converter, (b) boost converter, (c) buck converter.}
\label{fig:exp-ref-load}
\end{figure}

\begin{figure}[!htbp]
\centering
\includegraphics[scale=0.8]{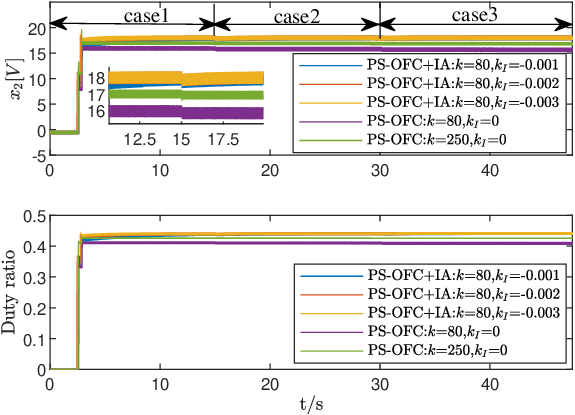}\\
{\small (a) }\\
\includegraphics[scale=0.8]{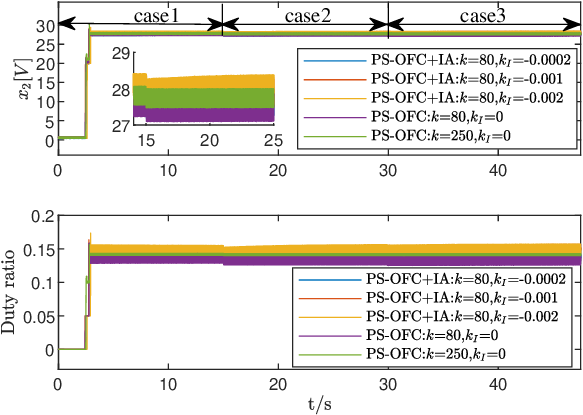}\\
{\small (b)}\\
\includegraphics[scale=0.8]{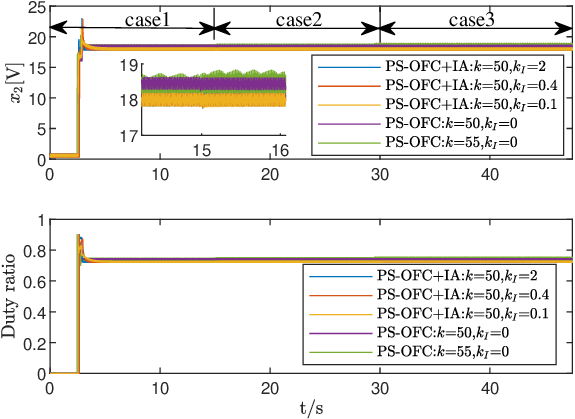}\\
{\small (c) }
\caption{Comparison of the proposed PS-OFC+IA, PS-OFC with large gain, PS-OFC with small gain for different load parameters. (a) Buck-boost converter, (b) boost converter, (c) buck converter.}
\label{fig:exp-add-load}
\end{figure}

\subsection{Robustness test}
Here, we will set different load parameters to assess the robustness. The considered cases for three converters are given as follows.
 Case 1: $R=60~\Omega$ and $P=1.2$~W.
Case 2: $R=50~\Omega$ and $P=1.2$~W. 
Case 3: $R=50~\Omega$ and $P=1.8$~W. 
The desired value $x_{2\star}$ is set as $18$~V for buck-boost converter and  $28$~V for boost converter as well as $18$~V for buck converter. The experimental results for the PS-OFC+IRG and  PS-OFC+IA schemes are presented in Figs. \ref{fig:exp-ref-load} and \ref{fig:exp-add-load}. It is observed that the integral action is added to further improve the robustness, though the PS-OFC is inherently insensitive to load parameters.

\section{Conclusion}\label{sec6}
We have presented in this paper both schemes PS-OFC+IRG and PS-OFC+IA for three converters to reduce the disturbance of current dynamics on the system convergence from the view of practical consideration.  The locally asymptotic stability result for the closed-loop systems under the controllers is proved, which provides the range of control gains.
Two schemes have been validated by means of experiment and it is shown that the proposed methods can effectively eliminate the steady state error caused by unmodeled dynamics. 

Our current research is to design a PS-OFC for other systems such as Zeta converter, which still captures the nice performance like this paper. Another challenging task is to explore large signal stability under the addition of integral action around non-passive output to the PS-OFC.

\end{document}